\RequirePackage[T1]{fontenc}
\documentclass[conference,10pt,letterpaper]{IEEEtran}
\usepackage{amsmath,amssymb,amsthm,graphicx,booktabs,cite,url}
\usepackage[hidelinks]{hyperref}
\usepackage{balance}
\usepackage{threeparttable}
\newcommand{\vect}{\operatorname{vec}}
\newcommand{\tr}{\operatorname{tr}}
\newcommand{\C}{\mathbb C}
\newcommand{\R}{\mathbb R}
\newcommand{\mat}[1]{\boldsymbol{#1}}
\newtheorem{proposition}{Proposition}
\title{Physics-Guided Learning for Structured Clutter Kernel Estimation in Monostatic MIMO-ISAC\thanks{This work has been submitted to the IEEE for possible publication. Copyright may be transferred without notice, after which this version may no longer be accessible.}}
\author{
\IEEEauthorblockN{
Rana Shahzaib Nasir$^{\star}$,
Eyerusalem Mamuye Birhan$^{\dagger}$,
Bassant Selim$^{\ddagger}$,
Georges Kaddoum$^{\dagger}$, and Wael Jaafar$^{\star}$
}
\IEEEauthorblockA{
$^{\star}$Department of Software Engineering and IT, 
$^{\dagger}$Department of Electrical Engineering,
$^{\ddagger}$Department of Systems Engineering\\
\'Ecole de technologie sup\'erieure (\'ETS),
Montr\'eal, Canada
}
}

\IEEEoverridecommandlockouts
\begin{document}
\bstctlcite{IEEEexample:BSTcontrol}
\raggedbottom
\maketitle
\begin{abstract}
In monostatic multiple-input multiple-output integrated sensing
and communication (MIMO-ISAC), altering the transmit covariance
changes the received clutter covariance even in a stationary
environment. While a waveform-independent clutter kernel enables covariance prediction under new transmit configurations, its high
dimensionality complicates estimation from limited observations. For matched $N$-element uniform linear arrays with uncorrelated far-field scattering, we represent the spatial clutter kernel using
$4N-3$ real angular moments: 61 parameters instead of a
$256\times256$ complex operator for $N=16$. Under these
assumptions, two specially constructed positive-definite
transmit covariance probes identify the kernel from exact
receive covariances. For finite snapshots, a permutation-invariant
network predicts nonnegative angular weights, and a fixed
physical decoder reconstructs the kernel. A noise-adaptive
nonnegative fit corrects the weights using the measurements.
Paired simulations across 15 budgets (2--8 probes,
4--64 snapshots per probe) show that the network-only
estimator has lower median kernel normalized mean-square
error (NMSE) than all five classical methods at every budget. Hybrid correction reduces pooled kernel NMSE
from 0.0263 to 0.0249 and beamforming loss from 0.366 to
0.312~dB, giving the lowest pooled values among seven
estimators. Network-only and hybrid values average five
per-seed medians. In network-only ablations, removing Toeplitz
structure raises median beamforming loss from 0.37 to
10.7~dB; allowing signed weights raises it to 2.1~dB.
Under four-scatterer, dominant-scatterer and narrow-sector
shifts, correction reduces the original-training network's
kernel error by 65--87\% at eight probes and 64 snapshots.
Angular nonnegative least squares nevertheless retains lower
kernel error under all three shifts. Recovery fails at
0~dB scene-power clutter-to-noise ratio.
\end{abstract}

\begin{figure*}[!t]
  \centering
  \includegraphics[width=\textwidth]{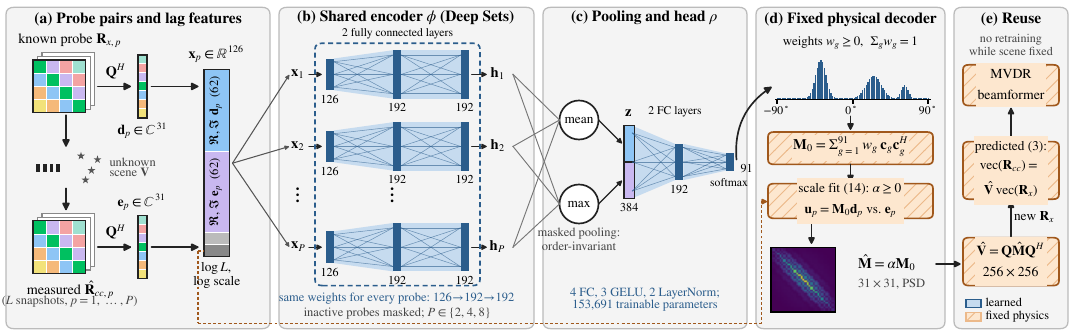}
 \caption{Network-only estimator: (a) lag features from probe-response
pairs; (b) shared encoder; (c) permutation-invariant pooling and
angular-weight prediction; (d) fixed physical decoder and power
fit; (e) covariance prediction for MVDR under a new waveform.
Matrices and weights are illustrative.}
  \label{fig:method}
\end{figure*}
\section{Introduction}
\label{sec:introduction}

Integrated sensing and communication (ISAC) shares wireless
resources for communication and radar sensing~\cite{liu_integrated_2022},
but clutter can obscure weak targets. Changing the transmit
covariance alters received clutter even in a stationary scene.
Luo et al.~\cite{luo_integrated_2024} investigated cluttered ISAC,
while Aubry et al.~\cite{aubry_knowledge-aided_2013} studied
knowledge-aided transmit and receive design under signal-dependent
clutter. This dependence motivates a reusable covariance mapping.
Liu et al.~\cite{liu_clutter-aware_2026} described a waveform-independent
kernel mapping transmit to received clutter covariance and estimated
the kernel by positive-semidefinite (PSD) fitting with low-rank
or Kronecker priors.
Their example used 5,000 probing realizations, without characterizing
the exact matched-array structure or the number of physically
admissible probes sufficient for identification.

With 16 transmit and receive antennas, the kernel is a
$256\times256$ complex operator, requiring structure for estimation
from few measurements. Co-array methods exploited antenna-position
differences~\cite{pal_nested_2010,pal_multiple_2012}; structured
covariance estimators used structure such as Toeplitz or PSD constraints with limited
observations~\cite{burg_estimation_1982,romero_compression_2015,
du_toeplitz_2020,stoica_spice_2011}. Learning-based methods
reconstructed spatial covariances from limited or noisy
observations~\cite{barthelme_doa_2021,diskin_self-supervised_2024}.
These foundations address covariance estimation rather than
identification of a reusable operator under changing transmit
configurations.

To address the challenges outlined above, in this study, we use the spatial
structure of the clutter kernel in monostatic MIMO-ISAC
with matched, co-located uniform linear arrays (ULAs)
and uncorrelated far-field scattering. Kernel entries depend on receive- and transmit-array lag
differences, forming the fourth-order difference
co-array~\cite{pal_multiple_2012}. The exact angular-moment
representation follows from geometry and scattering, without
a low-rank approximation. Unlike recovery from arbitrary
matrix-vector observations~\cite{halikias_structured_2024}, probes
must be physically admissible transmit covariances~\cite{stoica_probing_2007}.
Our contributions are:

\begin{itemize}
\item We represent the $N^2\times N^2$ clutter kernel exactly
by $4N-3$ real angular moments for matched $N$-element ULAs.
Under the stated array and scattering assumptions, two specially
constructed positive-definite transmit covariance probes can identify
the kernel from exact receive covariances.

\item A physics-guided set network combines a shared encoder
and permutation-invariant pooling~\cite{zaheer_deep_2017}.
A fixed physical decoder reconstructs kernels from nonnegative
angular weights under the assumed model. A noise-adaptive
nonnegative fit corrects the weights with a penalty toward the
network prediction. Network-only ablations show increased
beamforming loss without Toeplitz structure or with signed weights.

\item We compare network-only estimation and hybrid correction
of the same original-training network against five classical
methods across 15 budgets, measuring kernel error, covariance
transfer and sensing loss. Network-only kernel NMSE is lower
than all five at every matched budget. The hybrid has the lowest
pooled kernel NMSE and sensing loss among seven estimators.
Scene-shift tests and secondary widened-training studies retain
classical-method advantages and failure at 0~dB scene-power CNR.
\end{itemize}

\section{System Model}

Consider one subcarrier of a monostatic MIMO orthogonal
frequency-division multiplexing (MIMO-OFDM) ISAC system.
Co-located, parallel transmit and receive ULAs each have $N$
elements with half-wavelength carrier spacing. Far-field scatterers
have identical transmit and receive angles. The scene stays fixed
during acquisition and prediction. For zero-based antenna index
$r$, the unit-norm steering vector is
\begin{equation}
 [\mat a(\theta)]_r=N^{-1/2}e^{-j\pi\chi r\sin\theta},
 \quad \chi=1+n\Delta f/f_0 .
\end{equation}
Here, $n$, $f_0$ and $\Delta f$ denote subcarrier index, carrier frequency, and subcarrier spacing. 

We assume uncorrelated scatterer returns~\cite{liu_clutter-aware_2026}, approximating
ground clutter with many independent scatterers
whose cross terms vanish on average. Coherent multipath is excluded.

For scatterers at angles $\theta_c$, let
$\mat a_c=\mat a(\theta_c)$. With effective powers
$p_c\ge0$ and transmit covariance $\mat R_x\succeq0$,
the clutter covariance is:
\begin{equation}
 \mat R_{\rm cc}(\mat R_x)=\sum_c p_c
 (\mat a_c^H\mat R_x\mat a_c)
 \mat a_c\mat a_c^H .
 \label{eq:cov}
\end{equation}
In Eq.~\eqref{eq:cov}~\cite{liu_clutter-aware_2026},
$\mat a_c^H\mat R_x\mat a_c$ is the transmit power towards
scatterer $c$ and $\mat a_c\mat a_c^H$ its spatial receive response.
Our conjugated transmit-steering convention
$\mat a_{{\rm tx},c}=\mat a_c^*$ makes this power equal to
$\mat a_{{\rm tx},c}^T\mat R_x\mat a_{{\rm tx},c}^*$.
Vectorization gives
\begin{equation}
 \vect(\mat R_{\rm cc})=\mat V\vect(\mat R_x),
 \qquad
 \mat V=\sum_c p_c\mat v_c\mat v_c^H,
 \label{eq:kernel}
\end{equation}
where $\mat v_c=\vect(\mat a_c\mat a_c^H)$.
For a fixed scene and subcarrier, kernel
$\mat V\in\C^{N^2\times N^2}$ is independent
of the transmit covariance. 

\section{Kernel Structure and Identifiability}

The array geometry determines how we can
represent the clutter kernel and what information
the probes must provide to identify it.

\subsection{Exact Angular-Moment Representation}

Let $h=N-1$, and index a kernel row by receive pair
$(r,s)$ and a column by transmit pair $(u,v)$, with
$r,s,u,v\in\{0,\ldots,N-1\}$. Expanding
the steering products in Eq.~\eqref{eq:kernel} yields the following
kernel entries and angular moments:
\begin{align}
 [\mat V]_{(r,s),(u,v)}&
=N^{-2}\mu[(r-s)-(u-v)],
 \label{eq:collapse}\\
 \mu[m]&=\sum_c p_c e^{-j\pi\chi m\sin\theta_c},
 \quad |m|\leq2h.
 \label{eq:moments}
\end{align}
The combined lags $m$ form the fourth-order
difference co-array of the ULA~\cite{pal_multiple_2012}.
Since $\mu[-m]=\mu[m]^*$ and $\mu[0]$ is real,
the independent real moment coordinates are:
\begin{equation}
 \mat\beta=[\mu[0],\Re\mu[1],\Im\mu[1],\ldots,
 \Re\mu[2h],\Im\mu[2h]]^T\in\R^{4N-3}.
 \label{eq:dof}
\end{equation}
For $N=16$, one real zero-lag and 30 complex moments
(61 real numbers) determine every entry without identifying
scatterers. Continuous nonnegative angular power is also covered.

For numerical estimation, define the lag-selection matrix
$\mat J\in\R^{N^2\times(2N-1)}$ by
$[\mat J]_{(r,s),k}=1$ if $r-s=k$, and zero
otherwise, using column-major 
vectorization and $k\in\{-h,\ldots,h\}$.
Matrix $\mat J$ repeats each lag across $q_k=N-|k|$ antenna
pairs. Define
\begin{equation}
 \begin{split}
 \mat Q&=\mat J\operatorname{diag}(q_k^{-1/2}),
 \quad \mat Q^H\mat Q=\mat I,\\
 \mat D&=\operatorname{diag}(\sqrt{q_k}/N),
 \qquad [\mat T]_{k,\ell}=\mu[k-\ell],
 \end{split}
\end{equation}
Here, $k,\ell\in\{-h,\ldots,h\}$ and $\mat I$ is
the identity. Matrix $\mat Q$ normalizes the lag basis,
$\mat D$ accounts for lag multiplicities, and $\mat T$
collects angular moments. The reduced core
$\mat M\in\C^{(2N-1)\times(2N-1)}$ and full kernel satisfy
\begin{equation}
 \mat M=\mat D\mat T\mat D,\qquad
 \mat V=\mat Q\mat M\mat Q^H .
 \label{eq:core}
\end{equation}
Matrix $\mat T$ is Hermitian Toeplitz and
positive semidefinite (PSD), since it is a
nonnegative sum of angular steering-vector
outer products. For $\chi\geq1$ and the full
angular domain $\theta\in[-\pi/2,\pi/2]$,
the spatial frequencies cover the unit circle. By the Carath\'eodory--Toeplitz theorem, the
feasible moment set is thus exactly
$\{\mat\beta:\mat T(\mat\beta)\succeq0\}$~\cite{stoica_spectral_2005,yang_gridless_2015}.
The diagonal scaling makes $\mat M$ generally non-Toeplitz. Orthonormal $\mat Q$ gives $\operatorname{rank}(\mat V)\leq2N-1$
and lifts $\mat M$ to antenna-pair coordinates. Unlike a generic low-rank prior, the model restricts
the column space of $\mat V$ to $\operatorname{span}(\mat J)$
and constrains $\mat T$ to be Toeplitz. 
For $N=16$, rank is at most 31. A general Hermitian
$31\times31$ core contains 961 real coordinates,
versus 61 here.


\subsection{Two-Probe Kernel Identifiability}

A single probe
produces a Hermitian Toeplitz receive covariance
with at most $2N-1$ real coordinates, insufficient
to identify the full-dimensional $4N-3$ moment
family for $N\geq2$. Two suitably designed
probes suffice.

\begin{proposition}
Under the stated model with $N\geq2$, uncorrelated scatterer returns, and a fixed scene, there exist two
positive-definite, unit-trace transmit
covariances that identify the clutter
kernel from exact receive covariances.
\end{proposition}

\begin{proof}
Let $\mat\delta_0,\mat\delta_h\in\R^N$ be standard basis vectors
for entries 0 and $h$. Choose $0<\epsilon<1$
and
\begin{equation}
 \mat R_1=\mat I/N,\qquad
  \mat R_2=[\mat I+\epsilon(\mat\delta_0\mat\delta_h^T+
 \mat\delta_h\mat\delta_0^T)]/N.
\end{equation}
The covariances are positive definite with unit trace.
For $i\in\{1,2\}$ and $r-s=k$, define
$\widetilde y_i[k]=N^2[\mat R_{\rm cc}(\mat R_i)]_{r,s}$.
Equation~\eqref{eq:collapse} gives, for $|k|\leq h$,
\begin{equation}
 \begin{split}
 \widetilde y_1[k]&=\mu[k],\\
 \widetilde y_2[k]&=\mu[k]+\frac{\epsilon}{N}
 \big(\mu[k-h]+\mu[k+h]\big).
 \end{split}
\end{equation}
The first probe determines moments with
$|k|\leq h$. For $k=1,\ldots,h$, the second
recovers $\mu[k+h]$ from known $\mu[k-h]$. Conjugate symmetry
supplies the remaining negative lags, identifying
the kernel.
\end{proof}
Two covariance probes require observations to estimate their
responses, not just two raw snapshots, and give no finite-sample
guarantee. Section~\ref{sec:results} compares constructed and random probes.

\section{Structured Clutter Kernel Estimation}

Covariance estimates are imperfect because they
are based on limited snapshots. We use the known
kernel structure to constrain the possible estimates.

\subsection{Covariance Probing and Measurement Model}

For each known transmit covariance $\mat R_{x,p}$,
$p=1,\ldots,P$, we collect $L$ independent
snapshots $\mat y_{p,\ell}\sim
\mathcal{CN}(\mat 0,\mat R_{{\rm cc},p}
+\sigma^2\mat I)$, where $\ell=1,\ldots,L$,
$\mat R_{{\rm cc},p}=\mat R_{\rm cc}(\mat R_{x,p})$,
and $\sigma^2$ is the known noise variance.
Transmit precoding can realize each covariance
probe~\cite{liu_clutter-aware_2026}, e.g., in a dedicated sensing
interval. We model receive snapshots without specifying frame
scheduling. The noise-subtracted sample covariance is
\begin{equation}
 \widehat{\mat R}_{{\rm cc},p}
 =\frac{1}{L}\sum_{\ell=1}^{L}
 \mat y_{p,\ell}\mat y_{p,\ell}^H
 -\sigma^2\mat I.
\end{equation}
Projecting the transmit and estimated clutter covariances
onto the reduced space of Eq.~\eqref{eq:core} gives
\begin{equation}
 \mat d_p=\mat Q^H\vect(\mat R_{x,p}),\qquad
 \mat e_p=\mat Q^H\vect(
 \widehat{\mat R}_{{\rm cc},p}).
 \label{eq:measurements}
\end{equation}
Exact covariances give $\mat e_p=\mat M\mat d_p$.
With finite snapshots, we fit one core $\mat M$ to all $P$
noisy probe responses.

Each network input pairs excitation $\mat d_p$
with its measured response $\mat e_p$.
For $N=16$, their real and imaginary parts give 124 features;
the logarithms of $L$ and receive scale give 126 per probe.
Transmit features are normalized by each probe's norm, and receive features by the mean response norm across active probes. The scale feature retains the removed scale.


\subsection{Physics-Guided Learning Architecture}

In Fig.~\ref{fig:method}, a shared encoder processes each probe-response
pair. Elementwise mean and max pooling over active probes make
the output order-invariant, allowing one network to handle
$P\in\{2,4,8\}$~\cite{zaheer_deep_2017}. It has four fully connected
layers, three GELU activations, two layer normalizations and
153,691 trainable parameters.

The head outputs nonnegative softmax weights $w_g$,
with $\sum_g w_g=1$, on 91 angles spaced $2^\circ$
apart from $-90^\circ$ to $90^\circ$. Defining
$[\mat c_g]_k=(\sqrt{q_k}/N)
e^{-j\pi\chi k\sin\theta_g}$, the fixed
physics-based decoder constructs the following:
\begin{equation}
 \mat M_0=\sum_{g=1}^{91}
 w_g\mat c_g\mat c_g^H.
  \label{eq:decoder}
\end{equation}
This gives a PSD core with
angular-moment structure on the
chosen angular grid. Weights represent
an angular mixture, not uniquely
identified scatterers.

We recover clutter power by fitting
a nonnegative scale to the unnormalized
measurements. With $\mat u_p=\mat M_0\mat d_p$,
\begin{equation}
 \alpha=\max\left\{0,
 \frac{\sum_p\Re(\mat u_p^H\mat e_p)}
 {\max(\sum_p\|\mat u_p\|_2^2,10^{-24})}\right\},
 \quad\widehat{\mat M}=\alpha\mat M_0.
 \label{eq:scale}
\end{equation}
The kernel then predicts the clutter covariance for
any new transmit covariance through
Eqs.~\eqref{eq:kernel} and~\eqref{eq:core}, without
retraining while the scene stays fixed.


\subsection{Noise-Adaptive Hybrid Correction}

The hybrid fits nonnegative angular weights to the measurements
while penalizing deviations from the network prediction.
Let $\mat z$ stack the real and imaginary parts of
$\mat e_p$ over all probes. Column $g$ of $\mat H$
stacks the real and imaginary parts of
$\mat c_g\mat c_g^H\mat d_p$ in the same order.
With $\mat w_0=\alpha[w_1,\ldots,w_{91}]^T$, solve
\begin{equation}
 \mat w_\lambda
 =\arg\min_{\mat v\geq0}
 \|\mat H\mat v-\mat z\|_2^2
 +\lambda\|\mat v-\mat w_0\|_2^2.
 \label{eq:hybrid}
\end{equation}
We set
\begin{equation}
 \lambda=
 \frac{c\widehat{s}^{\,2}}
 {\max\{\|\mat w_0\|_2^2/91,10^{-300}\}},
 \qquad
 \widehat{s}^{\,2}=\frac{\widehat{\nu}}{\dim(\mat z)},
 \label{eq:hybrid_lambda}
\end{equation}
where $\widehat{\nu}$ estimates measurement-error energy.
Lag-error correlations are not modeled. For each network,
$c=100$ was selected from $\{10^j:j=-3,\ldots,3\}$ by
minimizing pooled median kernel NMSE on 200 matched
validation scenes (two draws each, all 15 budgets).
Form the Toeplitz covariance
$[\widetilde{\mat R}_p]_{rs}
=e_p[r-s]/\sqrt{q_{r-s}}+\sigma^2\delta_{rs}$,
where $\delta_{rs}$ is the Kronecker delta.
For Gaussian snapshots, the estimated lag-error energy is
\begin{equation}
 \widehat{\epsilon}_{p,k}
 =\frac{1}{Lq_k}
 \sum_{\substack{r-s=k\\r'-s'=k}}
 [\widetilde{\mat R}_p]_{rr'}
 [\widetilde{\mat R}_p]_{s's}.
 \label{eq:lag_error_energy}
\end{equation}
Collect these values in $\widehat{\mat\epsilon}_p$.
We correct the bias from using measured covariances
before summing:
\begin{equation}
 \widehat{\nu}
 =\max\left\{
 \sum_{p=1}^{P}\mat 1^T
 (\mat I+\mat B/L)^{-1}\widehat{\mat\epsilon}_p,
 10^{-300}\right\},
 \label{eq:hybrid_noise}
\end{equation}
where $B_{km}=(q_k-|m|)_+/(q_kq_m)$,
$|k|,|m|\leq N-1$, and $(x)_+=\max(x,0)$.
Only measured responses and known receiver-noise variance
are used.

If $\|\mat H\mat w_\lambda-\mat z\|_2^2>1.5\widehat{\nu}$,
a discrepancy guard uses 14 bisections in $\log\lambda$
over $[10^{-8},10^8]\|\mat H\|_F^2/91$ to seek a residual
of $\widehat{\nu}$. If the lower-endpoint residual already
exceeds this target, its fit is retained. The threshold
1.5 was selected on shifts constructed from 200 validation
scenes separate from those used to select $c$.
We decode the selected weights through
Eq.~\eqref{eq:decoder} and refit power using
Eq.~\eqref{eq:scale}. This final rescaling can change
the residual checked by the guard.


\subsection{Training Objective and Classical Baselines}
After the scale fit, the network is trained without
hybrid correction by minimizing $\mathcal L=\log(1+E_K)+0.25\log(1+E_R)$, where $E_K$
is the kernel normalized mean-square error (NMSE) and
$E_R$ the response NMSE over seven extra steered probes,
also used to score covariance transfer.

We compare five classical estimators: co-array least
squares (LS) with eigenvalue clipping, unconstrained
61-parameter moment LS, 80-iteration approximate
projected LS, angular nonnegative LS (NNLS), and gridless
PSD Toeplitz estimation. NNLS uses the decoder's 91-angle
dictionary, an untransformed lag residual, and a
trace-scaled $10^{-8}$ penalty. The gridless estimator,
which adds a PSD Toeplitz constraint and a diagonally
weighted residual, solves
\begin{equation}
 \min_{\mat\beta:\mat T(\mat\beta)\succeq0}
 \sum_p\|\mat T(\mat\beta)\mat D\mat d_p
 -\mat D^{-1}\mat e_p\|_2^2
 +\eta\|\mat\beta\|_2^2,
 \label{eq:gridless}
\end{equation}
with $\eta=10^{-10}\tr(\mat A^T\mat A)/61$ for real design
matrix $\mat A$. All estimators use the scale fit in
Eq.~\eqref{eq:scale}.


\section{Experimental Results}

We evaluate the estimators through kernel accuracy,
covariance prediction, and beamforming performance.

\subsection{Experimental Setup}

\begin{figure*}[t]
 \centering
 \includegraphics[width=\textwidth]{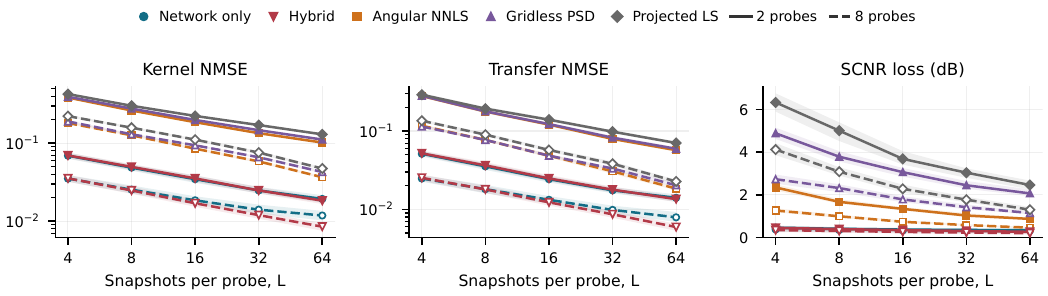}
 \caption{Matched-scene results. Network-only and hybrid
curves average five per-seed medians; classical curves
show medians. Shading indicates 95\% confidence intervals.}
 \label{fig:matched}
\end{figure*}
Following the array and OFDM configuration
of~\cite{liu_clutter-aware_2026}, we used $N=16$,
$f_0=28$~GHz and $\Delta f=120$~kHz, selecting
$n=256$ from the 512-subcarrier grid. Our 40,000
simulated scenes used equally represented levels:
25--50, 60--100 or 110--150 scatterers; $40^\circ$
or $90^\circ$ sectors with random centers, or the full
$180^\circ$; and log-normal radar cross-sections (RCS)
with means 35, 40 or 45~dBsm and spreads 0.5, 1.5
or 3~dB. Scatterers occupied 35 and 45~m rings equally,
at evenly spaced sector angles, with powers from the
radar equation and a ground-clutter reflectivity model.
The split contained 28,000 training, 6,000 validation
and 6,000 test scenes. To limit comparison cost, we
selected the first 250 scenes of the randomly shuffled
test split, separate from training and validation.
Four draws per scene gave 1,000 paired cases per budget,
shared by all seven estimators over 15 budgets:
$P\in\{2,4,8\}$ probes and
$L\in\{4,8,16,32,64\}$ snapshots per probe.

Training-scene $P$ and $L$ were drawn once and fixed.
Three-beam covariance probes were assigned once with probability
0.2 per training scene, giving a fixed subset of 5,571 scenes
reused on subsequent presentations. Remaining training scenes and all validation
and test scenes used unit-trace complex-Wishart probes. We trained with AdamW~\cite{loshchilov_decoupled_2019}
for 30 epochs (batch size 128, learning rate $10^{-3}$
with cosine decay, weight decay $10^{-5}$ and gradient
clipping at 5), retaining the best validation checkpoint.

Known acquisition noise $\sigma^2$ gave scene-power
clutter-to-noise ratio (CNR) $\sum_c p_c/\sigma^2$
of 83--102~dB on matched test scenes. Scene-power
CNR uses total scatterer power, whereas per-antenna CNR
$\tr(\mat R_{\rm cc})/(N\sigma^2)$ uses average received
clutter power. Separate sensing noise gave 30~dB
per-antenna CNR for MVDR evaluation. Bootstrap confidence
intervals resampled whole scenes with trained networks fixed.

Kernel NMSE was
$E_K=\|\widehat{\mat M}-\mat M\|_F^2/\|\mat M\|_F^2$,
equal to the corresponding ratio for $\mat V$.
Covariance-transfer NMSE was
\begin{equation}
 E_R=
 \frac{\sum_{t=1}^{7}
 \|(\widehat{\mat M}-\mat M)\mat d'_t\|_2^2}
 {\max\{\sum_{t=1}^{7}\|\mat M\mat d'_t\|_2^2,10^{-24}\}},
\end{equation}
where $\mat d'_t=\mat Q^H\vect(\mat R'_{x,t})$
for steered probes at $0^\circ$, $\pm20^\circ$,
$\pm45^\circ$ and $\pm70^\circ$. These probes were
excluded from test-scene acquisition but used in
the training loss.

Minimum-variance distortionless-response (MVDR) beamformers
used predicted clutter covariances. All methods added
sensing-noise covariance and diagonal loading of
$10^{-10}$ times the resulting mean diagonal, without
additional PSD correction. For true clutter-plus-noise
covariance $\mat R$, target steering vector $\mat b$
and $\widehat{\mat w}^H\mat b=1$, signal-to-clutter-plus-noise
ratio (SCNR) loss relative to the true-covariance oracle was
$\Delta_{\rm SCNR}=10\log_{10}[
(\mat b^H\mat R^{-1}\mat b)
(\widehat{\mat w}^H\mat R\widehat{\mat w})]$.
Each case reports the median over three transmit beams
($-30^\circ$, $0^\circ$, $30^\circ$) and 13 target
directions ($-60^\circ$ to $60^\circ$):
39 losses, with zero optimal.

\subsection{Kernel Estimation and Beamforming}\label{sec:results}

Fig.~\ref{fig:matched} shows two- and eight-probe results.
Table~\ref{tab:matched} pools all 15 budgets. Accuracy and SCNR entries use medians over all cases
and budgets. For network-only and hybrid results,
we average the five per-seed medians. Network-only kernel NMSE was lower than all
five classical methods at every budget in every training
seed. NNLS had 4.93 times its kernel NMSE (scene-clustered
95\% bootstrap interval $[4.40,5.52]$).

\begin{table}[!t]
\centering
\caption{Matched-scene results over all 15 budgets.}
\label{tab:matched}
\begin{tabular}{@{}lrrrr@{}}
\toprule
Estimator & Kernel & Transfer & SCNR (dB) & Time (ms)\\
\midrule
Network only & 0.0263 & 0.0181 & 0.366 & 0.80\\
\textbf{Hybrid} & \textbf{0.0249} & \textbf{0.0173}
 & \textbf{0.312} & 3.18\\
Angular NNLS & 0.1295 & 0.0759 & 1.034 & 22.7\\
Gridless PSD & 0.1380 & 0.0779 & 2.392 & 610\\
Projected LS & 0.1605 & 0.0907 & 3.090 & 41.1\\
Moment LS & 1.8798 & 0.6749 & 13.438 & 3.14\\
Co-array LS & 0.8099 & 0.7380 & 14.228 & 0.40\\
\bottomrule
\end{tabular}
\end{table}

The hybrid achieved the lowest pooled kernel NMSE,
transfer NMSE and SCNR loss among seven estimators.
Relative to network-only estimation, median kernel NMSE
improved at seven budgets and increased at eight,
by at most 2.4\%.

Reusing the first measured covariance after a waveform
change incurred 4.841~dB SCNR loss. The gridless solver
met its stopping certificate in 70.93\% of cases.
All returned estimates were included.

The constructed pair (Proposition~1, $\epsilon=0.9$)
improved moment-LS conditioning over two random probes
($1.4\times10^3$ vs.\ $4.2\times10^7$; 100 test scenes).
Finite-snapshot median NMSE nevertheless remained large:
1.6 vs.\ 21 at $L=64$. Network-only and NNLS errors
changed by at most 15\% between pairs, including a sweep
down to 0~dB acquisition per-antenna CNR referenced to
average received clutter power under $\mat R_x=\mat I/N$.
At 30~dB and $L=16$, network-only median NMSE was 0.027
with constructed probes and 0.029 with random probes.
Network-only estimation was less sensitive to probe
choice than moment LS.

\subsection{Decoder Ablation}
We retrained two network-only decoder variants under the
same setup. Ablation~A removed angular structure by outputting a lower-triangular complex
matrix $\mat G$ (961 real outputs instead of 91;
321,601 parameters), yielding a unit-trace PSD core
$\mat M_0=\mat G\mat G^H/\tr(\mat G\mat G^H)$ without
Toeplitz structure in $\mat D^{-1}\mat M_0\mat D^{-1}$.
Ablation~B retained the 91 atoms in Eq.~\eqref{eq:decoder}
but used signed weights normalized by their absolute sum,
preserving Toeplitz structure without guaranteeing PSD.
SCNR loss rose to 10.71~dB for A and 2.08~dB for B,
both worse than NNLS, although B matched the control's
kernel NMSE (Table~\ref{tab:ablation}). The Invalid column reports the percentage of non-PSD
covariances used for beamforming. A PSD kernel alone
does not ensure that Eq.~\eqref{eq:kernel} maps PSD
transmit covariances to PSD receive covariances.
Nonnegative angular weights guarantee this through
Eq.~\eqref{eq:cov}.

\begin{table}[!b]
\centering
\begin{threeparttable}
\caption{Decoder ablation: pooled medians over 15 budgets, averaged over two seeds.}
\label{tab:ablation}
\begin{tabular}{@{}lrrrr@{}}
\toprule
Decoder & Kernel & Transfer & SCNR (dB) & Invalid\\
\midrule
Network-only control & 0.0263 & 0.0181 & 0.37 & 0\%\\
A: no Toeplitz       & 0.0342 & 0.0209 & 10.71 & 99\%\\
B: signed weights    & 0.0257 & 0.0178 & 2.08  & 70\%\\
Angular NNLS         & 0.1297 & 0.0759 & 1.03  & 0\%\\
\bottomrule
\end{tabular}
\end{threeparttable}
\end{table}

\begin{figure}[t]
 \centering
 \includegraphics[width=\columnwidth]{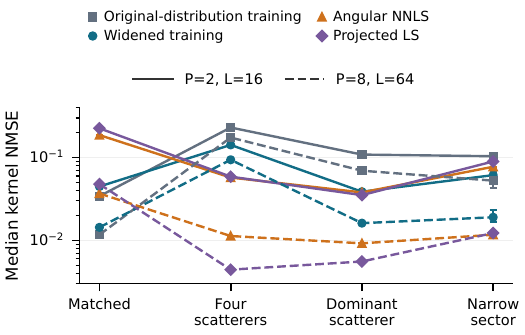}
 \caption{Network-only and classical kernel NMSE under
matched and shifted scenes. Network curves show the
mean and range of five per-seed medians.}
 \label{fig:widened}
\end{figure}

\subsection{Computational Cost}
\label{sec:cost}

A separate timing study measured network-only estimation
and five classical methods from measurements to scaled
kernel, one case at a time on one AMD Ryzen 5 5600U CPU
thread (Table~\ref{tab:matched}, median of 15 budget means).
Network-only estimation took 0.80~ms per case.
Only co-array LS was faster, at substantially lower
accuracy. Repeating the single-case
protocol for five trained networks gave mean hybrid
time 3.18~ms per case.

\subsection{Generalization Under Scene Shifts}
Original and widened training used the same
architecture, data split, 28,000 training scenes
and five initialization seeds each. Widened training
replaced 16,800 training scenes with scenes containing 2--160 scatterers, broader power imbalance,
narrow angular sectors and scene-power CNR of 0--103~dB.
Validation and test sets remained unchanged. We evaluated
200 held-out scenes,
four draws each, at $(P,L)=(2,16)$ and $(8,64)$ under
three power-preserving shifts: four equal-power scatterers (one subset per scene),
one scatterer with 70\% of scene power, and a $10^\circ$
angular sector. Hybrid correction
settings were fixed for both training variants.

Before correction, widened training reduced median kernel
NMSE by 46\%, 77\% and 63\% under the three shifts at
$(8,64)$ (five-seed means; Fig.~\ref{fig:widened}).
At this budget, its SCNR loss remained above NNLS under
all three shifts (Table~\ref{tab:widened}).
At $(2,16)$, the widened network had the lowest
narrow-sector kernel NMSE among six methods in every seed.
Across both budgets, NNLS and projected LS had lower
kernel NMSE in every seed in all other shifted cases.
Widening increased median kernel NMSE by 32--36\%
on the 6,000 original-distribution test scenes.

\begin{table}[!t]
\centering
\caption{SCNR loss (dB) at $(P,L)=(8,64)$.
Network-based entries average five per-seed medians.}
\label{tab:widened}
\setlength{\tabcolsep}{3pt}
\begin{tabular}{@{}lrrrrr@{}}
\toprule
 & \multicolumn{2}{c}{Original}
 & \multicolumn{2}{c}{Widened} & \\
\cmidrule(lr){2-3}\cmidrule(lr){4-5}
Scene & Network & Hybrid & Network & Hybrid & NNLS\\
\midrule
Matched
 & 0.33 & \textbf{0.20} & 0.47 & 0.28 & 0.47\\
Four scatterers
 & 6.63 & 3.03 & 4.94 & 3.00 & \textbf{2.41}\\
Dominant scatterer
 & 1.83 & 0.96 & 1.59 & \textbf{0.68} & 1.08\\
Narrow sector
 & 3.66 & 1.72 & 1.84 & 1.08 & \textbf{0.51}\\
\bottomrule
\end{tabular}
\end{table}

At $(8,64)$, hybrid correction reduced SCNR loss under
all three shifts for both training variants
(Table~\ref{tab:widened}). With original training,
kernel NMSE fell by 65--87\% relative to network-only
estimation (five-seed means), improving every seed,
but remained above NNLS and projected LS under all
three shifts. With widened training, hybrid kernel
NMSE was lower than NNLS and projected LS in narrow
sectors.

The widening study is exploratory: scene generation
used whole-cache summaries including held-out scenes.
At 0~dB scene-power CNR, recovery remained unsuccessful.
The original-training hybrid's kernel NMSE was 2.97
at $(8,64)$ and 121 at $(2,16)$.

\section{Conclusion}
Under the matched-ULA and uncorrelated far-field scattering
model, $4N-3$ real angular moments (61 for $N=16$)
represent the clutter kernel, which is identifiable from
exact receive covariances using two designed positive-definite
probes. Under matched conditions, the original-training hybrid
achieved the lowest pooled kernel NMSE (0.0249) and SCNR loss
(0.312~dB) among seven estimators (mean of five per-seed
medians). Broader training improved shifted-scene accuracy
at the expense of matched-scene accuracy. At eight probes
and 64 snapshots, NNLS retained lower kernel error than
the original-training hybrid under all three shifts.
All results are simulation-based, and kernel estimation
degraded substantially at 0~dB scene-power CNR. Future work
will investigate robustness under broader scene and
acquisition conditions.

\section*{Acknowledgment}
This work is supported by the MITACS Globalink Research Internship (GRI) program. OpenAI and Anthropic Claude were used for
paper editing. 

\bibliographystyle{IEEEtran}
\bibliography{references}
\end{document}